\documentclass{article}
\usepackage{authblk}
\usepackage[utf8]{inputenc}
\usepackage{amsmath,amssymb,amsfonts,amsthm}
\usepackage{physics}
\usepackage{dsfont}
\usepackage{graphicx}
\usepackage{xcolor}
\usepackage{booktabs}
\usepackage{cancel}
\usepackage[numbers,sort&compress,square]{natbib}
\usepackage{color}
\usepackage{bbm}
\usepackage[linktocpage]{hyperref}
\usepackage{appendix}
\hypersetup{colorlinks=true,citecolor=blue,linkcolor=blue, urlcolor=blue, breaklinks=true}
\usepackage[eulergreek]{sansmath}
\usepackage{mathtools}
\usepackage{scalerel}

\usepackage{ulem}

\usepackage{bm} %allows for bold math type
\usepackage{subfigure} %allows for 2x2 figures
\usepackage{environ}
\usepackage{url}
\usepackage{hyperref}
\usepackage[margin=1in]{geometry}

\usepackage{environ}
\NewEnviron{eqs}{%
\begin{equation}\begin{split}
    \BODY
\end{split}\end{equation}}

\newcommand{\Z}{\mathbb Z}

\newtheorem{theorem}{Theorem}[section]

\graphicspath{{./Figures/}}

\begin{document}

\title{Anomaly Bounds on Central Charge in Quantum Spin Chains}

\author[1, $*$]{Ryohei Kobayashi}
\author[2,3, $\dagger$]{Maissam Barkeshli}

\affil[1]{Department of Applied Physics, The University of Tokyo, Tokyo 113-8656, Japan}
\affil[2]{Department of Physics and Joint Quantum Institute, University of Maryland,
College Park, Maryland 20742, USA}
\affil[3]{Anthropic, San Francisco, CA}

\renewcommand*{\thefootnote}{$*$}
\footnotetext[1]{Contact author: ryohei.k@ap.t.u-tokyo.ac.jp}

\renewcommand*{\thefootnote}{$\dagger$}
\footnotetext[1]{Contact author: maissam@umd.edu}

\renewcommand{\thefootnote}{\arabic{footnote}}

\date{\today}

\maketitle

\begin{abstract}
The Lieb–Schultz–Mattis (LSM) theorem forces a one-dimensional spin chain to remain gapless when its symmetries are unbroken. We show that the LSM anomaly places a lower bound on the central charge of a rational conformal field theory (CFT) describing the symmetric gapless state. We consider a translation-invariant spin chain with onsite $\mathbb Z_n\times\mathbb Z_n$ symmetry with a primitive projective representation per unit cell. For $n$ a prime power, we prove that a unitary rational CFT matching this anomaly with a unique vacuum must satisfy $c\ge n-1$. When $n=2$, this bound applies to generic unitary CFTs without the assumption of rationality. The proof combines anomaly-enforced degeneracies in twisted sectors with the modular properties of CFT characters. The $SU(n)_1$ Wess–Zumino–Witten theory saturates the bound. We also derive central charge bounds for more general finite-group anomalies that enforce multiplets in twisted sectors.
\end{abstract}

\tableofcontents

%%%%%%%%%%%%%%%%%%%%%%%%%%%%%%%%%%%%%%%%%%%%%%%%%%%%%%%%%%%%%%%%%%%%%%%%%%%%%%%%%%%%%%%%%%%%%%%%%%%%%%%%%%%%%%%%

\section{Introduction and summary}

Consider a one-dimensional spin chain with a half-odd integer spin per unit cell. The Lieb–Schultz–Mattis (LSM) theorem~\cite{LiebSchultzMattis1961} and its generalizations \cite{Oshikawa2000, Hastings2004, OgataTasaki2019, OgataTachikawaTasaki2021} forbid a trivially gapped ground state that preserves spin rotation and unit lattice translation. If none of the symmetries are spontaneously broken, the chain must be gapless. The nontrivial spectrum at low energy reflects a mixed ’t Hooft anomaly between spin rotation and lattice translation \cite{cheng2016translational,Cho2017anomaly,Metlitski2018intrinsic,ChengSeiberg2023,zou2026lieb}. Many gapless spin chains are described at long distances by a conformal field theory (CFT). A natural question is whether the LSM anomaly has further dynamical consequences, such as imposing constraints on the central charge of the CFT. 

For a unitary CFT with a faithful ${PSU}(n)$ symmetry and chiral central charges $c_L=c_R=c$, the conserved currents give an immediate answer. They generate an affine $\mathfrak{su}(n)$ algebra, and its Sugawara stress tensor contributes to the central charge~\cite{Sugawara1968}. The remaining contribution is non-negative due to unitarity, and leads to the bound $c\geq n-1$. This bound follows from a symmetry group alone, regardless of whether it carries an 't Hooft anomaly.

In this paper, we explore constraints on the central charge of CFTs coming from anomalous finite symmetries. A simple LSM anomaly with finite internal symmetry occurs with $\Z_n\times\Z_n$ onsite symmetry, together with the lattice translation symmetry, if each unit cell contains a projective representation of $\Z_n \times \Z_n$. Ref.~\cite{AlaviradBarkeshli2021} conjectured that this $\Z_n\times \Z_n$ LSM anomaly enforces a lower bound on the central charge $c \geq n- 1$. 

Specifically, we consider a spin chain on a 1D tensor product Hilbert space $\mathcal H=\bigotimes_j\mathcal H_j$, where $j$ labels onsite Hilbert spaces. Translation by a unit cell is denoted by the operator $\sf T$. The internal symmetry $G=\mathbb Z_n\times\mathbb Z_n$ acts onsite. Its two generators $X$ and $Y$ are given by a product of onsite unitaries $u_X, u_Y$ per site, and these onsite operators follow the algebra
\begin{align}
u_Yu_X=e^{2\pi i/n}u_Xu_Y~.
\end{align}
The algebra of symmetry operators implies that each unit cell forms an $n$-dimensional projective representation of the $\Z_n \times \Z_n$ symmetry. In more modern language, although the onsite symmetry action trivializes the purely internal anomaly in $H^3(G,U(1))$~\cite{ElseNayak2014}, the above algebra of onsite unitaries leads to a mixed 't Hooft anomaly with translation symmetry, with the class generating $H^2(G,U(1)) = \mathbb Z_n$~\cite{Seifnashri2024lsm}, and prohibits a trivial symmetric gapped state. 

Our main result is that for $n=p^k$ a prime power, a unitary \textit{rational} CFT with a unique vacuum and $c_L=c_R=c$ that matches this LSM anomaly must obey 
\begin{align}
    c\ge n-1~.
\end{align}
The proof combines anomaly-enforced degeneracies in twisted sectors with the modular transformation properties of CFT characters.
This bound is saturated by ${SU}(n)_1$ Wess–Zumino–Witten theory of the antiferromagnetic Heisenberg chain with one fundamental spin per site, carrying $c=n-1$~\cite{PhysRevB.36.5291, YaoHsiehOshikawa2019, Tanizaki2018SU3, ChengSeiberg2023}. A proof is found in Sec.~\ref{subsec:cbound}.

When $n=2$, the above statement is promoted to a bound for generic unitary CFT, thanks to the fact that any unitary CFT with a unique vacuum carrying $c<1$ is rational~\cite{Friedan:1983xq}. See Theorem \ref{thm:LSMn=2}. Note that the above bound no longer applies when $n$ is not a prime power, e.g., $n=6$ LSM anomaly is matched by $SU(2)_1\times SU(3)_1$ with $c=3 < 6-1$. 

The above result is a special case of a more general phenomenon, whereby 't Hooft anomalies impose lower bounds on the central charge of CFTs. Accordingly, Theorem \ref{thm:LSMfinitegroup} provides a generalization  to generic finite group anomalies. 

While the current proof is specialized to the case of rational CFTs, it would be interesting to understand similar bounds for irrational CFTs as well, which we leave for future work. 
We note that previous works have also explored various constraints imposed by anomalies on CFTs, including selection rules for symmetry-preserving RG flows~\cite{FuruyaOshikawa2017, ChangLinShaoWangYin2019}, bounds on the scaling dimensions of charged and symmetry-invariant operators~\cite{LinShao2019, LinShao2021, LanzettaFidkowski2023}, and bounds relating the central charge to boundary degeneracies in CFTs describing transitions between distinct SPT phases~\cite{Cordova:2022lms}.

\section{LSM bounds on central charge of RCFT}
\label{sec:proof}

\subsection{Central charge bound}
\label{subsec:cbound}
Let us consider a spin chain with onsite $\Z_n\times\Z_n$ symmetry and lattice translation symmetry, with a mixed LSM anomaly arising from a primitive projective representation per unit cell whose cohomology class generates $H^2(\Z_n\times\Z_n, U(1))$.
We will show the following statement:
\begin{theorem}
\label{thm:LSM}
    A unitary rational CFT with a unique vacuum, $c_L=c_R=c$ that realizes the $\Z_n\times \Z_n\times \text{translation}$ LSM anomaly with $n=p^k$ prime power has $c\ge n-1$. Here, we assume that the left- and right-moving rational chiral subalgebras used in the character decomposition can be chosen so that they commute with a fixed $\Z_n$ symmetry generator $X$, ensuring that each twisted Hilbert space $\mathcal{H}_{X^{\alpha}}$ with $\alpha\in\Z_n$ decomposes into a finite sum of their irreducible representations.
\end{theorem}

In particular, when $n=2$, any unitary CFT with $c < 1$ with unique vacuum is rational, and its chiral algebra is the Virasoro algebra~\cite{Friedan:1983xq}. Therefore the assumptions in Theorem \ref{thm:LSM} about rationality and commutativity with the chiral subalgebra are satisfied with any unitary CFT with $c<1$, so the above statement is promoted to generic unitary CFT at $n=2$:

\begin{theorem}
\label{thm:LSMn=2}
    A unitary CFT with a unique vacuum, $c_L=c_R=c$ that realizes the $\Z_2\times \Z_2\times \text{translation}$ LSM anomaly  has $c\ge 1$. 
\end{theorem}

A straightforward extension of the proof of Theorem~\ref{thm:LSM} yields the same bound for $\Z_n\times\Z_n\times\Z_n$ symmetry with a type III 't Hooft anomaly. 

\begin{theorem}
\label{thm:LSM_typeIII}
    Consider a $\Z_n\times \Z_n\times \Z_n$ symmetry with the type III 't Hooft anomaly $\omega=\frac{2\pi}{n}a_1\cup a_2\cup a_3$, where $a_i$ denotes the $\Z_n$ background gauge fields that describes the element $\omega\in H^3(\Z_n, U(1))$ for inflow. A unitary rational CFT with a unique vacuum, $c_L=c_R=c$ that realizes the type III $\Z_n^3$ anomaly with $n=p^k$ prime power has $c\ge n-1$. We assume that the left- and right-moving rational chiral subalgebras used in the character decomposition can be chosen so that they commute with a fixed $\Z_n$ symmetry generator $X$.
\end{theorem}

The bound of Theorem \ref{thm:LSM} extends to a generic finite group $G$ with an 't Hooft anomaly. 
\begin{theorem}
\label{thm:LSMfinitegroup}
Let us consider a 1D spin chain with a finite internal symmetry 
$G$ with an 't Hooft anomaly $\omega\in H^3(G, U(1))$. 
Suppose that $g\in G$ with order $n=p^k$ generates a non-anomalous subgroup $\langle g\rangle\subset G$. The twisted Hilbert space $\mathcal{H}_g$ has a symmetry action of the centralizer $C_G(g):\{h\in G | gh = hg\}$, and then the projective representation of $C_G(g)$ in the twisted Hilbert space is given by a slant product $i_g\omega\in H^2(C_G(g), U(1))$~\cite{Barkeshli2023codimension}. If one of the Sylow $p$-subgroups $P\subset C_G(g)$ (i.e., one of the largest subgroups whose group order is a power of $p$) carries the multiplicity
\begin{align}
    p^{m} := \text{lowest dimension of the irreducible projective representation with the class $i_g(\omega)|_P$}~,
\end{align}
then the central charge of the unitary RCFT with anomalous $G$ symmetry carrying a unique vacuum and $c_L=c_R=c$ has $c\ge m(p-1)$.
We assume that the left- and right-moving rational chiral subalgebras used in the character decomposition can be chosen so that they commute with $g\in G$.
\end{theorem}

The central charge bounds and theories saturating the bounds are summarized in Table \ref{tab:examples}.

\begin{table}[!htbp]
\centering
\begin{minipage}{\linewidth}
\small
\setlength{\tabcolsep}{2pt}
\renewcommand{\arraystretch}{1.12}
\begin{tabular*}{\linewidth}{@{\extracolsep{\fill}}lcc@{}}
\toprule
{Symmetry and anomaly} & {Bound on $c$} & {CFT realization} \\
\midrule
$(\mathbb Z_{p^k})^3$, type III \quad $\omega=\frac{2\pi }{p^k}(a_1a_2a_3)$
 & $c\geq p^k-1$ (Thm.~\ref{thm:LSM_typeIII}) & $\mathrm{SU}(p^k)_1$ \\

 & $c\geq k(p-1)$ (Thm.~\ref{thm:LSMfinitegroup}) & $c=p^k-1$ \\
\addlinespace[3pt]
$(\mathbb Z_p)^{2m+1}$, $\omega=\frac{2\pi }{p}\left(a_0\sum_{i=1}^{m}a_{2i-1}a_{2i}\right)$
 & $c\geq m(p-1)$ (Thm.~\ref{thm:LSMfinitegroup}) & $\mathrm{SU}(p)_1^{\otimes m}$ \\
 \midrule
Finite $G$, $(i_g\omega)|_P\neq 0$ for $p$-power order element $g\in G$
 & $c\geq p-1$ (Thm.~\ref{thm:LSMfinitegroup}) & \begin{tabular}[c]{@{}c@{}}$\mathrm{SU}(p)_1$ for $G=\mathbb Z_p^3$ \\ with type III \end{tabular} \\
\addlinespace[3pt]
Abelian $G$, type I and II anomalies
 & No bound obtained & \begin{tabular}[c]{@{}c@{}}Compact boson ($c=1$)\\for $G=\mathbb{Z}_n$ with type I, \\ $G=\Z_n\times \Z_n$ with type II \end{tabular} \\
\bottomrule
\end{tabular*}
\par\smallskip
\end{minipage}

\caption{Central charge bounds for $c_L=c_R=c$ for finite internal symmetries. $\{a_i\}$ denotes gauge fields of finite cyclic groups that describe the SPT response for inflow. In contrast to the type III anomalies with nontrivial bounds, the type I, II anomalies with the responses $\omega_{\text{I}} = \frac{2\pi}{n}a_1\frac{d \hat{a}_1}{n}$, $\omega_{\text{II}} =\frac{2\pi}{n}a_1\frac{d \hat{a}_2}{n}$ ($\hat{a}$ denotes $\Z_{n^2}$ lift) are realized by a compact boson with $c=1$, where a $\Z_n\times \Z_n$ subgroup of the $U(1)_m\times U(1)_w$ symmetry of a compact boson has a type II anomaly. Indeed, for type I, II anomalies the slant product $i_g\omega$ is trivial for generic group elements $g\in G$, therefore the anomaly does not lead to multiplets in the twisted Hilbert spaces.}
\label{tab:examples}
\end{table}

\subsection{Proof of central charge bound}

Let us show Theorem \ref{subsec:cbound}. The proof of Theorem \ref{thm:LSMfinitegroup} is relegated to Appendix \ref{app:generalization}.

Denote the $\Z_n\times\Z_n$ symmetry operators by $X, Y$ and the lattice translation by $\sf{T}$. The LSM anomaly implies that the ${\sf T}, Y$ act on the twisted Hilbert space $\mathcal{H}_{X^\alpha}$ by the projective representation~\cite{YaoOshikawa2021, ChengSeiberg2023}: 
\begin{align}
    Y{\sf T} = e^{\frac{2\pi i \alpha}{n}} {\sf T}Y~, \quad YX = XY~, \quad {\sf T}X=X{\sf T}~\quad \text{within twisted Hilbert space $\mathcal{H}_{X^\alpha}$~.}
    \label{eq:algebra in twisted hilbert space}
\end{align}
This algebra can be seen by placing the $X^\alpha$ defect on the edge between sites $L$ and $1$ of a periodic chain, which realizes the twisted boundary condition. The ordinary translation ${\sf T}_0$ moves the defect by one lattice unit. Therefore, the translation that preserves the twisted Hamiltonian is ${\sf T}=u_{X,1}^{\alpha}{\sf T}_0$, modified by the onsite symmetry action. The commutator between $Y$ and ${\sf T}$ is determined by the projective representation at the site 1, which gives the above algebra.

We study the above symmetry action in the infrared RCFT. A CFT partition function evaluated in the twisted Hilbert space $\mathcal{H}_{X^\alpha}$ is given by
\begin{align}
    Z_{(\alpha,\beta)}(\tau) = \Tr_{\mathcal{H}_{X^\alpha}}\left[X^\beta q^{L_0-\frac{c}{24}} \overline{q}^{\overline{L}_0-\frac{c}{24}}\right]~, \quad q=e^{2\pi i\tau}~,
\end{align}
with $\alpha, \beta\in\Z_n$. 
We assume that the left- and right-moving chiral subalgebras used in the character decomposition can be chosen to commute with the symmetry $X$. As a result, each $X^\alpha$-twisted Hilbert space decomposes into a finite sum of their irreducible representations. Let $\chi_i^L$ and $\chi_j^R$ denote the corresponding characters. Taking the trace in the $X^\alpha$-twisted sector gives
\begin{align}
Z_{(\alpha,0)}(\tau)
=\sum_{i,j}M_{ij}^{(\alpha,0)}\chi_i^L(\tau)\chi_j^R(-\bar\tau)~,
\qquad M_{ij}^{(\alpha,0)}\in\mathbb Z_{\geq 0}~.
\end{align}
Here $M_{ij}^{(\alpha,0)}$ counts the multiplicity of the representation $(i,j)$ in that sector. 

Let us insert the symmetry action in the trace. Since the $\Z_n$ symmetry $X$ is onsite, it satisfies $X^n=1$ on each twisted Hilbert space. $X$ further commutes with the chiral subalgebra for the characters, so the symmetry $X^\beta$ acts on each of its irreducible representations by the $\Z_n$ phase, meaning that the coefficient $M_{i,j}^{(\alpha, \beta)}$ is valued in $\Z[e^{\frac{2\pi i}{n}}]$,
\begin{align}
    Z_{(\alpha, \beta)}(\tau) = \sum_{i,j} M_{i,j}^{(\alpha, \beta)} \chi^L_i(\tau)\chi^R_j(-\overline{\tau})~, \quad M_{i,j}^{(\alpha, \beta)} \in\Z[e^{\frac{2\pi i}{n}}]~.
\end{align}

Due to the symmetry algebra of the LSM anomaly, each eigenspace of $(L_0, \overline{L}_0)=(h,\overline{h})$ in the twisted Hilbert space $\mathcal{H}_{X^\alpha}$ forms a projective representation of $Y, {\sf T}$ symmetry. This implies that when $Z_{(\alpha, \beta)}(\tau)$ is expanded in the sum of $e^{2\pi i \tau(h-\frac{c_L}{24})}e^{-2\pi i \overline{\tau}(\overline{h}-\frac{c_R}{24})}$ factors, each coefficient in the expansion has to be valued in  $n/\text{gcd}(\alpha,n)\cdot \Z[e^{\frac{2\pi i}{n}}]$.

Let us recall a few basic properties of the RCFT partition functions and characters utilized in the proof.
\begin{itemize}
    \item{\bf Modular property} \quad  The partition function with non-anomalous $\Z_n$ symmetry is covariant under the $\gamma\in SL(2,\Z)$ modular transformation,
\begin{align}
    Z_{(\alpha, \beta)}(\gamma\tau) = Z_{(\alpha, \beta)\gamma}(\tau)~,
\end{align}
where $\gamma$ acts on the $\Z_n$ holonomy $(\alpha, \beta)$ by right matrix multiplication, and on the modular parameter by the Mobius transformation
\begin{align}
    \gamma\tau = \frac{A\tau + B}{C\tau + D}~, \quad
    \gamma = \begin{pmatrix}
        A & B \\
        C & D
    \end{pmatrix}~.
\end{align}

\item{\bf Congruence subgroup property}\quad  In general, the chiral character transforms according to a representation $\rho$ of $SL(2,\Z)$. Let us focus on left-moving characters:
\begin{align}
    \chi^L_i(\gamma\tau) = \sum_j \rho_L(\gamma)_{i,j}\chi^L_j(\tau)~, \quad \gamma\in SL(2,\Z)~,
\end{align}
with $\rho_L$ an ordinary representation of $SL(2,\Z)$ satisfying
\begin{align}
    \rho_L: \begin{pmatrix}
        0 & -1 \\
        1 & 0 \\
    \end{pmatrix}\mapsto S~, \quad
    \rho_L: \begin{pmatrix}
        1 & 1 \\
        0 & 1 \\
    \end{pmatrix}\mapsto T~.
\end{align}
An important result is the congruence subgroup property of the chiral character $\chi^L_i(\tau)$~\cite{Bantay2003, DongLinNg2015, HarveyWu2018}. It states that the kernel of the modular representation $\rho_L$ contains the following congruence subgroup $\Gamma(N_L)\subset SL(2,\Z)$,
\begin{align}
    \Gamma(N_L) = \left\{
    \begin{pmatrix}
        A & B \\
        C & D
    \end{pmatrix}
    \in SL(2,\Z): \quad 
    \begin{pmatrix}
        A & B \\
        C & D
    \end{pmatrix}
    =
    \begin{pmatrix}
        1 & 0 \\
        0 & 1
    \end{pmatrix} \mod N_L
    \right\}~,
\end{align}
with $N_L$ the smallest positive integer satisfying $T^{N_L}=\text{id}$, i.e., $e^{2\pi i N_L(h-\frac{c}{24})}=1$ for all eigenvalues $L_0=h$. We denote $N_L, N_R$ for left- and right-moving characters respectively, and define
\begin{align}
    N:= \text{lcm}(N_L, N_R)~.
\end{align}
\end{itemize}

\subsection*{Analytic continuation of modular parameters} 

Let us define a function
\begin{align}
    \widetilde{Z}_{(\alpha, \beta)}(x,y) = \sum_{i,j} M_{i,j}^{(\alpha, \beta)} \chi^L_i(x)\chi^R_j(y)~,
\end{align}
obtained by replacing modular parameters $(\tau, -\overline{\tau})$ with two independent variables $(x,y)\in \mathbb{H}\times \mathbb{H}$ in the twisted partition function, where $\mathbb{H}$ is the upper half complex plane. This is holomorphic on $\mathbb{H}\times \mathbb{H}$.
Several properties of the twisted partition function $Z_{(\alpha, \beta)}(\tau)$ continue to hold for $\widetilde{Z}_{(\alpha, \beta)}(x,y)$:
\begin{itemize}
    \item When $\widetilde{Z}_{(\alpha, \beta)}(x,y)$ is expanded in the sum of $e^{2\pi i x(h-\frac{c_L}{24})}e^{2\pi i y(\overline{h}-\frac{c_R}{24})}$ factors, each coefficient in the expansion is valued in
    \begin{align}
        \frac{n}{\gcd(\alpha,n)}\cdot \Z[e^{\frac{2\pi i}{n}}]~.
    \end{align}
    This is a consequence of the LSM anomaly.
    \item Using $-\overline{\gamma\tau}=\gamma^\sigma(-\overline{\tau})$ with
\begin{align}
\gamma = \begin{pmatrix}
        A & B \\
        C & D
    \end{pmatrix}~, \quad 
    \gamma^\sigma = \begin{pmatrix}
        A & -B \\
        -C & D
    \end{pmatrix}~,
\end{align}
the modular covariance of the partition function can be written as
\begin{align}
    \widetilde{Z}_{(\alpha, \beta)}(\gamma\tau, \gamma^\sigma (-\overline{\tau})) = \widetilde{Z}_{(\alpha, \beta)\gamma}(\tau, -\overline{\tau})~.
\end{align}
    In fact, this property continues to hold with generic independent variables $(x,y)$:
    \begin{align}
    \widetilde{Z}_{(\alpha, \beta)}(\gamma x, \gamma^\sigma y) = \widetilde{Z}_{(\alpha, \beta)\gamma}(x, y)~.
    \label{eq:modular extended variable}
\end{align}
This is understood from the identity theorem of the holomorphic function. Consider the variation $G(x,y) := \widetilde{Z}_{(\alpha, \beta)}(\gamma x, \gamma^\sigma y)-\widetilde{Z}_{(\alpha, \beta)\gamma}(x, y)$, which is holomorphic over $\mathbb{H}\times \mathbb{H}$ and becomes zero at a plane $\Sigma_0$ characterized by $(x,y) = (x, -\overline{x})$ due to the modular covariance. One wants to show $G(x,y)\equiv0$ over $\mathbb{H}\times \mathbb{H}$.
Consider a linear map $\Phi: (z_1, z_2)\to (z_1+iz_2, -z_1+iz_2)$, which transforms a real plane $z_1\in\mathbb{R}, z_2 > 0$ to $\Sigma_0$. $G\circ \Phi$ is a holomorphic function on $\Phi^{-1}(\mathbb{H}\times \mathbb{H})$ and becomes zero on the real plane. Then, one simply has to use the identity theorem twice: 1. Fix $z_2=t$ at a positive real number, then $(G\circ\Phi)(z_1,t)$ is holomorphic and becomes zero at a real axis $z_1\in\mathbb{R}$, therefore $(G\circ\Phi)(z_1,t)\equiv 0$, then \ 2. Fix any $z_1=s$, then $(G\circ\Phi)(s,z_2)$ is holomorphic and becomes zero at the real axis $z_2 > 0$, therefore $(G\circ\Phi)(z_1,z_2)\equiv 0$ everywhere. This completes the proof of \eqref{eq:modular extended variable}.

\item Due to the congruence subgroup property of characters, it is invariant under the independent action of $\nu,\nu'\in \Gamma(N)$ on both characters:
\begin{align}
    \widetilde{Z}_{(\alpha, \beta)}(\nu x, \nu' y) = \widetilde{Z}_{(\alpha, \beta)}(x, y)~, \quad \nu,\nu'\in \Gamma(N)~.
    \label{eq:congruence of tilde Z}
\end{align}

\end{itemize}

\subsection*{q-expansion and LSM anomaly}

We choose a prime $\ell$ satisfying $\ell \equiv -1 \mod N$, $\ell\neq p$. Then consider a function
\begin{align}
    \Psi_{(\alpha,\beta)}(\tau):= \widetilde{Z}_{(\alpha, \beta)}(\ell\tau, \tau)~.
\end{align}

We study the $q$-expansion of the function $\Psi_{(0,1)}(\gamma\tau)$. As described below, the state multiplicity from the LSM anomaly affects the coefficients in the $q$-expansions, which will later be used to constrain the central charge.
We write an element $\gamma\in SL(2,\Z)$ as
    \begin{align}
    \gamma = \begin{pmatrix}
        A & B \\
        C & D
    \end{pmatrix}~.
    \end{align}
\begin{itemize}
    \item When $C=0$ mod $n$, $\Psi_{(0,1)}(\gamma\tau)$ is shown to be expressed in terms of $\widetilde Z_{(0,\beta)}$, i.e., the partition function in the \textit{untwisted} Hilbert space. This can be shown by the equations \eqref{eq:gcd(ell,C)=ell}, \eqref{eq:gcd(ell,C)=1} derived later:
    \begin{enumerate}
        \item When $\gcd(\ell,C)=\ell$, due to \eqref{eq:gcd(ell,C)=ell} we get
        \begin{align}
            \Psi_{(0,1)}(\gamma\tau) = \Psi_{(-C,D)}(\tau) = \Psi_{(0,D)}(\tau) = q^{-(\ell c_L + c_R)/24} (1 +\dots)~,
            \label{eq:Psi at gcd(l,C)=l}
        \end{align}
        where $\dots$ has positive integer powers of $q$ with coefficients in $\Z[e^{\frac{2\pi i}{n}}]$.
        In the last equation, the limit simply extracts the leading contribution from the vacuum sector $h=\overline{h}=0$.
        \item When $\gcd(\ell,C)=1$, due to \eqref{eq:gcd(ell,C)=1} we get
        \begin{align}
            \Psi_{(0,1)}(\gamma\tau) = \widetilde{Z}_{(-C,D)}\left(\frac{\tau+j}{\ell},\tau\right) = \widetilde{Z}_{(0,D)}\left(\frac{\tau+j}{\ell},\tau\right) = e^{-\frac{2\pi i j}{\ell}\frac{c_L}{24}}q^{-\left(\frac{c_L}{\ell} + c_R\right)/24} (1 +\dots)~,
            \label{eq:Psi at gcd(l,C)=1}
        \end{align}
         where $\dots$ has positive integer powers of $q^{\frac{1}{\ell}}$ with coefficients in $\Z[e^{\frac{2\pi i}{n\ell}}]$.
    \end{enumerate}
    
    \item When $C\neq 0$ mod $n$, due to \eqref{eq:gcd(ell,C)=ell} or \eqref{eq:gcd(ell,C)=1}, $\Psi_{(0,1)}(\gamma\tau)$ rather corresponds to the \textit{twisted} partition function $\widetilde{Z}_{(-C,D)}$ living on the twisted Hilbert space $\mathcal{H}_{X^{-C}}$, each $(L_0, \overline{L}_0)$ eigenstate of which carries the degeneracy $\frac{n}{\gcd(n,C)}$ due to the LSM anomaly. Since $n=p^k$ is a prime power, one can write $p^m = \frac{n}{\gcd(n,C)}$ with some positive integer $m>0$. Thus the expression for $\Psi_{(0,1)}(\gamma\tau)$ has an overall factor of $p^m$:
    \begin{align}
        \Psi_{(0,1)}(\gamma\tau) = p^{m}\times (\dots)~,
    \end{align}
    where $\dots$ has integer powers of $q^{\frac{1}{n\ell}}$ with coefficients in $\Z[e^{\frac{2\pi i}{n\ell}}]$. 
\end{itemize}

\subsubsection*{Modular properties of $\Psi$} Here let us show the modular properties of the function $\Psi$ used above.
\begin{itemize}
    \item When $\gcd(\ell,C)=\ell$, $\Psi_{(\alpha,\beta)}$ satisfies
    \begin{align}
        \Psi_{(\alpha,\beta)}(\gamma\tau) = \Psi_{(\alpha, \beta)\gamma^\sigma}(\tau)~.
        \label{eq:gcd(ell,C)=ell}
    \end{align}
    Let us demonstrate this statement. First,
    $\ell\gamma\tau$ is regarded as the $SL(2,\Z)$ modular transformation of $(\ell\tau)$,
    \begin{align}
        \ell\gamma\tau = \gamma'(\ell\tau)~,\quad 
        \gamma' = 
        \begin{pmatrix}
        A & \ell B \\
        \frac{C}{\ell} & D
    \end{pmatrix}
    \in SL(2,\Z)~.
    \label{eq:l gamma tau gcd(l,C)=l}
    \end{align}
    Due to $\ell=-1$ mod $N$, we have $\gamma'\equiv \gamma^\sigma$ mod $N$, therefore $\gamma' = \nu\gamma^\sigma$ using $\nu\in \Gamma(N)$. Hence
    \begin{align}
        \Psi_{(\alpha,\beta)}(\gamma\tau) = \widetilde{Z}_{(\alpha, \beta)}(\nu\gamma^\sigma(\ell\tau), \gamma\tau) = \widetilde{Z}_{(\alpha, \beta)}(\gamma^\sigma(\ell\tau), \gamma\tau) = \Psi_{(\alpha, \beta)\gamma^\sigma}(\tau)~,
    \end{align}
    where we used \eqref{eq:congruence of tilde Z} in the second equation, and \eqref{eq:modular extended variable} in the last equation.
    \item When $\gcd(\ell,C)=1$, $\Psi_{(\alpha,\beta)}$ instead satisfies
    \begin{align}
        \Psi_{(\alpha,\beta)}(\gamma\tau) = \widetilde{Z}_{(\alpha, \beta)\gamma^\sigma}\left(\frac{\tau+j}{\ell},\tau\right)~,
        \label{eq:gcd(ell,C)=1}
    \end{align}
    where we choose $j\in \Z$ such that $jC=D$ mod $\ell$, and $j=0$ mod $N$. 
    This is shown in the similar logic as above. First, we rewrite $\ell\gamma\tau$ as
    \begin{align}
        \ell\gamma\tau = \gamma''((\tau+j)/\ell)~, \quad \gamma''=
        \begin{pmatrix}
        \ell A &  B-jA \\
        C & \frac{D-jC}{\ell}
    \end{pmatrix}\in SL(2,\Z)~.
    \label{eq:l gamma tau gcd(l,C)=1}
    \end{align}
    Due to $\ell=-1$ mod $N$ and $j=0$ mod $N$, we have $\gamma''\equiv -\gamma^\sigma$ mod $N$. Therefore $\gamma'' = -\nu\gamma^\sigma$ using $\nu\in \Gamma(N)$. $-1\in SL(2,\Z)$ acts trivially on the modular parameter $\tau$, so we obtain
    \begin{align}
        \Psi_{(\alpha,\beta)}(\gamma\tau) = \widetilde{Z}_{(\alpha, \beta)}(\nu\gamma^\sigma((\tau+j)/\ell), \gamma\tau) = \widetilde{Z}_{(\alpha, \beta)}(\gamma^\sigma((\tau+j)/\ell), \gamma\tau) = \widetilde{Z}_{(\alpha, \beta)\gamma^\sigma}((\tau+j)/\ell, \tau)~,
    \end{align}
    where we again used \eqref{eq:congruence of tilde Z} and then \eqref{eq:modular extended variable}.
\end{itemize}

\subsection*{Comparison function: $R(\tau)$}
\label{sec:comparison}
Next, we define a new function $R(\tau)$ from $\Psi_{(0,1)}(\tau)$ constructed above. This function is used to obtain a desired bound from its coefficients at $\gamma(i\infty)$ with $\gamma\in SL(2,\Z)$. We first introduce 
\begin{align}
    E(\tau) = \frac{\eta(\tau)^{24}}{\eta(n\tau)^{24}}~, 
\end{align}
where $\eta(\tau):= q^{\frac{1}{24}}\prod_{m\ge 1}(1-q^m)$ is the Dedekind eta function.

\subsubsection*{q-expansion of $E(\tau)$}
 $R(\tau)$ is a certain combination of $\Psi_{(0,1)}(\tau)$ and $E(\tau)$, so let us first study $q$-expansion of $E(\gamma\tau)=\eta(\gamma\tau)^{24}/\eta(n\gamma\tau)^{24}$.

$\eta^{24}$ transforms under modular transformations as
\begin{align}
\eta^{24}(\gamma\tau) = (C\tau+D)^{12}\eta^{24}(\tau)~, \quad
\gamma =
    \begin{pmatrix}
        A & B \\
        C & D
    \end{pmatrix}~.
\end{align}
For a given $\gamma\in SL(2,\Z)$, choose an integer $r$ satisfying $(C/\gcd(n,C))r = D$ mod $(n/\gcd(n,C))$. Then 
$n\gamma\tau$ can be rewritten by using the relation
\begin{align}
    \begin{pmatrix}
        nA & nB \\
        C & D
    \end{pmatrix}
=
\tilde\gamma 
\begin{pmatrix}
        \gcd(n,C) & r \\
        0 & \frac{n}{\gcd(n,C)}
    \end{pmatrix}~, \quad
    \tilde{\gamma} = \begin{pmatrix}
        \frac{n}{\gcd(n,C)}A & \gcd(n,C) B - Ar \\
        \frac{C}{\gcd(n,C)} & \frac{D-(C/\gcd(n,C))r}{n/(\gcd(n,C))}
    \end{pmatrix}
    \in SL(2,\Z)~,
\end{align}
from which we can express 
\begin{align}
    n\gamma\tau = \tilde\gamma \left(\frac{\gcd(n,C)\tau + r}{n/\gcd(n,C)}\right)~.
\end{align}
Therefore we obtain the asymptotic behavior of $E(\gamma\tau)$ with $q\to 0$ as
\begin{align}
\begin{split}
    E(\gamma\tau) &= \frac{\eta(\gamma\tau)^{24}}{\eta\left(\tilde\gamma \left(\frac{\gcd(n,C)\tau + r}{n/\gcd(n,C)}\right)\right)^{24}} \\
    &=\frac{(C\tau+D)^{12}\eta(\tau)^{24}}{\left(\frac{C\tau+D}{n/\gcd(n,C)}\right)^{12} \eta\left(\frac{\gcd(n,C)\tau + r}{n/\gcd(n,C)}\right)^{24}} \\
    &= \left(\frac{n}{\gcd(n,C)}\right)^{12} \frac{\eta(\tau)^{24}}{\eta\left(\frac{\gcd(n,C)\tau + r}{n/\gcd(n,C)}\right)^{24}} \\
    &= p^{12m} \cdot e^{-2\pi i \frac{\gcd(n,C)r}{n}} q^{1-\frac{\gcd(n,C)^2}{n}} (1 + \dots)~,
    \label{eq:asymptotic of E(gamma tau)}
    \end{split} 
\end{align}
where we recall $p^m = \frac{n}{\gcd(n,C)}$. In particular,
\begin{itemize}
    \item when $C=0$ mod $n$, $E(\gamma\tau) = q^{(1-n)}(1+\dots)$~, where $\dots$ denotes positive integer powers of $q$ with coefficients in $\Z[e^{\frac{2\pi i}{n\ell}}]$, 
    \item when $C\neq 0$ mod $n$, $E(\gamma\tau) = p^{12m}(\dots)$~, where $\dots$ denotes integer powers of $q^{\frac{1}{n}}$ with coefficients in $\Z[e^{\frac{2\pi i}{n\ell}}]$.
\end{itemize}

\subsubsection*{Definition and q-expansion of $R(\tau)$}
\label{subsubsec: asymptotic R(tau)}
Take a positive integer $M$ satisfying $Mc\in\Z$, where $c=c_L=c_R$ is the central charge. 
Now we define $R(\tau)$ as
\begin{align}
    R(\tau):= \frac{\Psi_{(0,1)}(\tau)^{24M(n-1)}}{(E(\ell\tau)^{c_L}E(\tau)^{c_R})^M }~.
\end{align}
Since the eta function $\eta(\tau)$ has no zero at $\mathbb{H}$, this function $R(\tau)$ is holomorphic on $\mathbb{H}$. Below we describe the $q$-expansion of $R(\gamma\tau)$:
\begin{itemize}
    \item When $C=0$ mod $n$, the leading contribution of the denominator and numerator of $R(\tau)$ are identical, therefore
\begin{align}
            R(\gamma\tau) = 1 + \dots
        \end{align}
        where $\dots$ denotes positive integer power of $q^{\frac{1}{\ell}}$ with coefficients in $\Z[e^{\frac{2\pi i}{n\ell}}]$.
    This can be explicitly checked as follows:
    \begin{enumerate}
        \item When $\gcd(\ell,C)=\ell$, using $\Psi_{(0,1)}(\gamma\tau) = q^{-(\ell c_L + c_R)/24}(1+\dots)$ due to \eqref{eq:Psi at gcd(l,C)=l},
        and $E(\gamma\tau) = q^{1-n}(1+\dots), E(\ell\gamma\tau) = E(\gamma'(\ell\tau)) = q^{\ell(1-n)}(1+\dots)$ (with $\gamma'$ given by \eqref{eq:l gamma tau gcd(l,C)=l}), the leading contribution of $R(\tau)$ in the $q$-expansion is 1.
        \item When $\gcd(\ell,C)=1$, using $\Psi_{(0,1)}(\gamma\tau) = e^{-\frac{2\pi i j}{\ell}\frac{c_L}{24}}q^{-\left(\frac{c_L}{\ell} + c_R\right)/24} (1 +\dots)$ due to \eqref{eq:Psi at gcd(l,C)=1}, and $E(\gamma\tau) = q^{1-n}(1+\dots), E(\ell\gamma\tau) = E(\gamma''((\tau+j)/\ell)) = (e^{\frac{2\pi i j}{\ell}}q^{\frac{1}{\ell}})^{1-n}(1+\dots)$ (with $\gamma''$ given by \eqref{eq:l gamma tau gcd(l,C)=1}), the leading contribution of $R(\tau)$ is again 1.
    \end{enumerate}

    \item When $C\neq 0$ mod $n$, both denominator and numerator carry an overall factor given by a power of $p$. $\Psi_{(0,1)}(\gamma\tau)^{24M(n-1)}$ has a factor of $p^{24mM(n-1)}$, while $(E(\ell\gamma\tau)^{c_L}E(\gamma\tau)^{c_R})^M$ has $p^{12mM (c_L+c_R)}$. Therefore $R(\tau)$ has the overall amplitude factor of
    \begin{align}
        R(\gamma\tau) = p^{12mM(2(n-1)-(c_L+c_R))} (\dots)~,
    \end{align}
    where $\dots$ has integer powers of $q^{\frac{1}{n\ell}}$ with coefficients in $\Z[e^{\frac{2\pi i}{n\ell}}]$. 
\end{itemize}

\subsubsection*{Comparison with $SU(n)_1$}
It is worth noting that the denominator of $R(\tau)$ is associated with the function $\Psi_{(0,1)}(\tau)$ for the $SU(n)_1$ Wess-Zumino-Witten theory. The twisted partition function of $SU(n)_1$ is given by~\footnote{This partition function is computed using a free boson representation of $SU(n)_1$ with $n$ bosons $\phi_1,\dots \phi_n$ satisfying $\sum_i\phi_i =0$, where $X$ acts by a cyclic permutation of bosons $X:\phi_i\to \phi_{i+1}$ mod $n$.}
\begin{align}
    Z_{(0,1)}^{SU(n)_1}(\tau) = \left\lvert \frac{\eta(\tau)}{\eta(n\tau)}\right\rvert^2~,
\end{align}
therefore the denominator $(E(\ell\tau)E(\tau))^{Mc}$ is the $24Mc$-th power of $\Psi_{(0,1)}(\tau)$ for the $SU(n)_1$ that saturates the bound,
\begin{align}
    R(\tau) = \frac{\left(\Psi_{(0,1)}(\tau)\right)^{24M(n-1)}}{\left(\Psi^{SU(n)_1}_{(0,1)}(\tau)\right)^{24Mc}}~.
\end{align}
This implies that $R(\tau)$ for $SU(n)_1$ satisfying $c=n-1$ becomes a constant without any pole. Meanwhile, we will see that when $c< n-1$, poles with prime power coefficients appear at $\gamma(i\infty)$, and a mismatch among the $q$-expansion coefficients leads to a contradiction that derives the bound.

\subsection*{Establishing central charge bound}

Now let us %take a large finite positive integer $s$, and
define a modular invariant
\begin{align}
    \mathcal{T}(\tau):= \sum_{[\gamma]\in SL(2,\Z)/\Gamma(n\ell)} \frac{R(\gamma\tau)}{E(\gamma\tau)}~,
    \label{eq:mathcalT}
\end{align}
where the sum is over the representatives $[\gamma]\in SL(2,\Z)/\Gamma(n\ell)$, with
\begin{align}
    \Gamma(n\ell) = \left\{
    \begin{pmatrix}
        A & B \\
        C & D
    \end{pmatrix}
    \in SL(2,\Z): \quad 
    \begin{pmatrix}
        A & B \\
        C & D
    \end{pmatrix}
    =
    \begin{pmatrix}
        1 & 0 \\
        0 & 1
    \end{pmatrix} \mod n\ell
    \right\}~.
\end{align}
One can show that both $R(\tau)$ and $E(\tau)$ are invariant under $\gamma\in \Gamma(n\ell)$ action:
\begin{itemize}
    \item $\Psi_{(0,1)}(\tau)$ in the numerator of $R(\tau)$ is invariant under $\gamma\in \Gamma(n\ell)$ action: since $\gcd(\ell,C)=\ell$ Eq.~\eqref{eq:gcd(ell,C)=ell} applies, therefore $\Psi_{(0,1)}(\gamma\tau) = \Psi_{(-C,D)}(\tau)$. Due to $\gamma\in \Gamma(n\ell)$, $C=0, D=1$ mod $n\ell$, hence $\Psi_{(0,1)}(\gamma\tau) = \Psi_{(0,1)}(\tau)$.
    \item $E(\ell\tau), E(\tau)$ are also invariant individually: using $n \gamma\tau = \gamma'(n\tau)$ as stated in \eqref{eq:l gamma tau gcd(l,C)=l} which is valid when $\gcd(n,C)=n$, we see that $\eta(\tau)^{24}$ and $\eta(n\tau)^{24}$ acquire the same modular factor $(C\tau+D)^{12}$, so their ratio $E(\tau)$ is invariant. The same argument applies to $E(\ell\tau)$. 
\end{itemize}
Therefore, the expression \eqref{eq:mathcalT} is independent of the choices of the representative. 
 Since $SL(2,\Z)/\Gamma(n\ell)$ is a finite group, \eqref{eq:mathcalT} is a finite sum. Thanks to the sum, $\mathcal{T}(\tau)$ is $SL(2,\Z)$ invariant: $\mathcal{T}(\tau)=\mathcal{T}(\gamma\tau)$. Accordingly $\mathcal{T}(\tau) = \mathcal{T}(\tau+1)$, therefore $\mathcal{T}(\tau)$ only contains integer powers of $q$ in the $q$-expansion. 
Define a Riemann surface $\mathbb{H}/SL(2,\Z)$, which is non-compact along $\tau\to i\infty$. One can make it compact by adding a single point $i\infty$, which gives a compact Riemann surface $\Sigma:= \mathbb{H}/SL(2,\Z) \cup \{i\infty\}$. Then $\mathcal{T}(\tau)$ is a function on $\Sigma$, holomorphic on $\mathbb{H}$ and has at most finite-order pole at $i\infty$.

Let us now prove the main Theorem \ref{thm:LSM} by contradiction. Suppose $c_L=c_R< n-1$. Let $\nu$ be the number of representatives $[\gamma]\in SL(2,\Z)/\Gamma(n\ell)$ with $C$ satisfying $C=0$ mod $n$. Due to the $q$-expansion of $E(\gamma\tau), R(\gamma\tau)$, we obtain the following contributions from each summand of $\mathcal{T}(\tau)$:

\begin{itemize}
    \item When $C=0$ mod $n$, $E(\gamma\tau) = q^{(1-n)}(1+\dots)$, $R(\gamma\tau) = 1 + \dots$, hence the leading contribution of $R(\gamma\tau)/E(\gamma\tau)= q^{n-1}(1+\dots)$. Since there are $\nu$ of such $[\gamma]$, the total contribution to $\mathcal{T}(\tau)$ is $\nu q^{n-1}(1+\dots)$.
    \item When $C\neq 0$ mod $n$, $E(\gamma\tau) = p^{12m}(\dots)$, $R(\gamma\tau) = p^{12mM(2(n-1)-(c_L+c_R))} (\dots)$ with $p^m=n/\gcd(n,C)$. Since $m\ge 1$, the sum of this part has an overall factor of
    \begin{align}
        p^{12(M(2(n-1)-(c_L+c_R))-1)}~.
    \end{align}
    In particular, writing the $q$-expansion of $\mathcal{T}(\tau)$ as
    \begin{align}
        \mathcal{T}(\tau) = \sum_{\mu\le j}a_j q^j~,
    \end{align}
    with $\mu\in\Z$ the minimal value of $j$, all coefficients $a_j$ with non-positive powers $j\le 0$ have the form $p^{12(M(2(n-1) -(c_L+c_R))-1)}\cdot \Z[e^{\frac{2\pi i}{n\ell}}]$, since they are only contributed from summands with $C\neq 0$ mod $n$.
\end{itemize}
Now introduce a $J$-function $J(\tau) = q^{-1}+744+\dots,$ which is $SL(2,\Z)$ invariant $J(\tau) = J(\gamma\tau)$ with integral coefficients in the $q$-expansion, holomorphic on $\mathbb{H}$ and has a single pole at $i\infty$ given by $q^{-1}$~\cite{MathWorldJFunction}. Since the leading order of $J(\tau)$ is $q^{-1}$, by adding a polynomial of $J$ to $\mathcal{T}$ as
\begin{align}
    \mathcal{T}'(\tau) = \mathcal{T}(\tau) +\sum_{1 \le d\le \text{max}(0,-\mu)}c_d J^d~, \quad c_d\in p^{12(M(2(n-1)-(c_L+c_R))-1)}\cdot \Z[e^{\frac{2\pi i}{n\ell}}]~,
\end{align}
one can obtain a modular invariant $\mathcal{T}'(\tau)= \mathcal{T}'(\gamma\tau)$ without any negative powers of $q$. The coefficients $c_d$ are explicitly obtained by inductively suppressing the largest negative power of $\mathcal{T}$ by adding the powers of $J$ and updating $\mathcal{T}$. This function $\mathcal{T}'$ is holomorphic on $\mathbb{H}$ and also holomorphic at $i\infty$, therefore holomorphic on the entire compact Riemann surface $\Sigma$. This implies that $\mathcal{T}'$ is a constant. Meanwhile, the coefficient of $\mathcal{T}'$ with degree $q^{n-1}$ has the form of
\begin{align}
    \nu + p^{12(M(2(n-1)-(c_L+c_R))-1)}\cdot \Z[e^{\frac{2\pi i}{n\ell}}]~.
    \label{eq:vanish}
\end{align}
Since $c_L=c_R<n-1$, one can take an integer $M$ large such that $\nu/p^{12(M(2(n-1)-(c_L+c_R))-1)}$ is not an integer, then this coefficient cannot vanish~\footnote{This can be explicitly seen as follows. If a quantity of the form \eqref{eq:vanish} vanishes, there exists a value $b\in \Z[e^{\frac{2\pi i}{n\ell}}]$ satisfying $b= -\nu/p^{12(M(2(n-1)-(c_L+c_R))-1)}$. $b\in \Z[e^{\frac{2\pi i}{n\ell}}]$ is an algebraic integer, at the same time a rational number, therefore $b$ must be an integer. This is impossible with our choice of $M$. }, leading to a contradiction with the fact that $\mathcal{T}'$ is a constant. This completes the proof of Theorem \ref{thm:LSM}. 

Replacing the translation symmetry $\mathsf{T}$ with another internal $\Z_n$ symmetry in \eqref{eq:algebra in twisted hilbert space} realizes the algebra for $\Z_n^3$ type III anomaly and yields the proof of Theorem \ref{thm:LSM_typeIII}.

\section*{Acknowledgments}
We thank Shu-Heng Shao for comments on the draft.
This work was developed through extensive interaction with the large language models Claude Fable 5.1, 5.2 and GPT-6.2, 6.3 Astra, which were used for finding the derivation and improving the readability of the human-written draft. The key idea of the proof studying the poles of $R(\tau)$ with anomaly-enforced prime coefficients was discovered by Claude.
The authors reconstructed the proof into an accessible form, and checked all statements and calculations in detail, for which we take full responsibility.
R.K. is supported by JST PRESTO Grant Number JPMJPR26A8, Japan, JSPS KAKENHI Grant-in-Aid No.26K24517, and the Department of Applied Physics, the University of Tokyo.

\appendix

\section{Proof of central charge bound for generic finite groups}
\label{app:generalization}

Here we prove Theorem \ref{thm:LSMfinitegroup} for the generic finite group anomaly.
As we have done in Theorem \ref{thm:LSM}, define $N$ by $N=\text{lcm}(N_L, N_R)$, and choose a prime $\ell\equiv -1$ mod $N$, $\ell\neq p$. The only modification is to replace the function $E(\tau)$ with the following $E_p(\tau)$:
\begin{align}
    E_p(\tau):=\frac{\eta(\tau)^{24}}{\eta(p\tau)^{24}}~,
\end{align}
and then define
\begin{align}
    R_p(\tau):= \frac{\Psi_{(0,1)}(\tau)^{24M(p-1)}}{(E_p(\ell\tau)^{c_L}E_p(\tau)^{c_R})^M }~, \quad
    \mathcal{T}_p(\tau):= \sum_{[\gamma]\in SL(2,\Z)/\Gamma(n\ell)} \frac{R_p(\gamma\tau)}{E_p(\gamma\tau)}~,
\end{align}
with $M$ a positive integer satisfying $Mc_L, Mc_R\in\Z$ which will be fixed later. Both $R_p(\tau), E_p(\tau)$ are invariant under $\gamma\in \Gamma(n\ell)$ actions, so $\mathcal{T}_p(\tau)$ is independent of the choices of representatives $[\gamma]\in SL(2,\Z)/\Gamma(n\ell)$. $\mathcal{T}_p(\tau)$ is again $SL(2,\Z)$ invariant, holomorphic on $\mathbb{H}$ with a finite-order pole at $i\infty$. Below we summarize the $q$-expansion of $R_p(\gamma\tau)$ and a summand of $\mathcal{T}_p(\tau)$:
\begin{enumerate}
    \item Type I: when $C=0$ mod $n$, $R_p(\gamma\tau) = 1 + \dots$, with positive powers of $q^{\frac{1}{n\ell}}$ and coefficients in $\Z[e^{\frac{2\pi i}{n\ell}}]$.
    \item Type II: when $\gcd(p,C)=1$, due to the LSM anomaly $\Psi^{(0,1)}(\dots)=p^m(\dots)$, and $E_p(\gamma\tau), E_p(\ell\gamma\tau) = p^{12}(\dots)$. Therefore
    \begin{align}
        R_p(\gamma\tau) = p^{12M(2m(p-1)-(c_L+c_R))}(\dots)~, \quad \frac{R_p(\gamma\tau)}{E_p(\gamma\tau)} = p^{12(M(2m(p-1)-(c_L+c_R))-1)}(\dots)~,
    \end{align}
    where $\dots$ are powers of $q^{\frac{1}{n\ell}}$ with coefficients in $\Z[e^{\frac{2\pi i}{n\ell}}]$.
    \item Type III: when $\gcd(p,C)=p$ but $C\neq 0$ mod $n$. This is a new case; by a modular transformation $\gamma$, $\Psi_{(0,1)}(\gamma\tau)$ evaluates at the twisted Hilbert space $\mathcal{H}_{g^{-C}}$. Since $\gcd(p,C)=p$, the element $g^{-C}\in G$ does not generate a whole group $\langle g\rangle$, therefore the anomaly does not necessarily enforce a nontrivial degeneracy in the twisted sector $\mathcal{H}_{g^{-C}}$. Using \eqref{eq:gcd(ell,C)=ell}, \eqref{eq:gcd(ell,C)=1}, the $q$-expansion of $\Psi_{(0,1)}(\gamma\tau)$ is given by  
    \begin{align}
        \Psi_{(0,1)}(\gamma\tau) =
        \begin{cases}
            q^{-\frac{\ell c_L}{24}} q^{-\frac{c_R}{24}} (M^{(-C,D)}_{0,0} + \dots) & \text{when $\gcd(\ell,C)=\ell$}~, \\
            e^{-\frac{2\pi i j c_L}{24\ell}}q^{-\frac{c_L}{24\ell}} q^{-\frac{c_R}{24}} (M^{(-C,D)}_{0,0} + \dots) & \text{when $\gcd(\ell,C)=1$}~,
        \end{cases}
    \end{align}
    where $M^{(-C,D)}_{0,0}$ is the number of vacuum $(h, \bar{h})=(0,0)$ in the twisted sector $\mathcal{H}_{g^\alpha}$ multiplied by the $g^D$ charge.\footnote{Modular $S$ covariance and unitarity give $Z_{(-C,0)}(it)=Z_{(0,C)}(i/t)=|Z_{(0,C)}(i/t)|\le Z_{(0,0)}(i/t) = Z_{(0,0)}(it)$. Dividing by $Z_{(0,0)}(it)$ and taking $t\to\infty$ gives $M^{(-C,0)}_{0,0}\le 1$ by uniqueness of the untwisted vacuum. The unitary insertion acts by a phase since the vacuum is at most one-dimensional, so $|M^{(-C,D)}_{0,0}|=M^{(-C,0)}_{0,0}\in\{0,1\}$.} The vacuum degeneracy $|M^{(-C,D)}_{0,0}|=M^{(-C,0)}_{0,0}$ is either 0 or 1. Meanwhile,
    \begin{align}
        (E_p(\ell\gamma\tau)^{c_L}E_p(\gamma\tau)^{c_R})^M =
        \begin{cases}
            (q^{-\frac{\ell c_L}{24}} q^{-\frac{c_R}{24}})^{24M(p-1)}(1+\dots)  & \text{when $\gcd(\ell,C)=\ell$}~, \\
            (e^{-\frac{2\pi i j c_L}{24\ell}}q^{-\frac{c_L}{24\ell}} q^{-\frac{c_R}{24}})^{24M(p-1)}(1+\dots) & \text{when $\gcd(\ell,C)=1$}~,
        \end{cases}
    \end{align}
\end{enumerate}
Therefore, the $q$-expansion of $R_p(\gamma\tau)$ has a form
\begin{align}
    R_p(\gamma\tau) = (M^{(-C,D)}_{0,0})^{24M(p-1)}+\dots~.
\end{align}

Now let us show Theorem \ref{thm:LSMfinitegroup} by contradiction; suppose that $c< m(p-1)$.  Denote $\nu$ by a number of type I elements $[\gamma]\in SL(2,\Z)/\Gamma(n\ell)$, and $\nu'$ by a number of type III elements satisfying $M_{0,0}^{(-C,0)}=1$.
In these cases, $1/E_p(\gamma\tau) = q^{p-1}(1+\dots)$, therefore by choosing $M$ divisible by $n$ to trivialize the phase factor from $M_{0,0}^{(-C,D)}$, these cases contribute to $\mathcal{T}_p(\tau)$ by $(\nu+\nu') q^{p-1} + \text{(higher powers)}$. Meanwhile, the non-positive powers of $\mathcal{T}_p(\tau)$ originates from type II elements, and they have an overall factor $p^{12(M(2m(p-1)-(c_L+c_R))-1)}$. By the same logic as the proof of Theorem \ref{thm:LSM}, a coefficient with the following form must vanish:
\begin{align}
    (\nu+\nu') + p^{12(M(2m(p-1)-(c_L+c_R))-1)}\cdot \Z[e^{\frac{2\pi i}{n\ell}}]
\end{align}
However, if we take $M$ to be a large positive integer divisible by $n$, such that $(\nu+\nu')/p^{12(M(2m(p-1)-(c_L+c_R))-1)}$ is not an integer, the above quantity cannot vanish. This leads to a contradiction and completes the proof of Theorem \ref{thm:LSMfinitegroup}.

\bibliographystyle{utphys}
\bibliography{bibliography}

\end{document}